\documentclass[a4paper,11pt]{article}
\pdfoutput=1
\usepackage{jheppub}
\usepackage{amsmath,amssymb,bm,booktabs,multirow}
\usepackage{tikz}
\usetikzlibrary{positioning,fit,backgrounds,arrows.meta,shapes.misc}
\usepackage[T1]{fontenc}
\usepackage{lineno}
\usepackage[capitalise]{cleveref}
\usepackage{placeins}
\graphicspath{{figures/}}

\newcommand{\LGeneral}{\mathcal{L}_{\rm \mathcal{G}}}
\newcommand{\LEff}{\mathcal{L}_{\rm Eff}}
\newcommand{\LMean}{\mathcal{L}_{\rm Mean}}
\newcommand{\LMS}{\mathcal{L}_{\rm MS}}
\newcommand{\LBB}{\mathcal{L}_{\rm BB}}
\newcommand{\LAdHoc}{\mathcal{L}_{\rm AdHoc}}

\newcommand{\LGtwo}{\mathcal{L}_{\rm G2}}
\newcommand{\LMC}{\mathcal{L}_{\rm MC}}
\newcommand{\chimod}{\chi^2_{\rm mod}}
\newcommand{\NMC}{N_{\rm MC}}
\newcommand{\meff}{{m^*}}
\newcommand{\weff}{{w^*}}
\newcommand{\meffj}{{m^*_j}}
\newcommand{\weffj}{{w^*_j}}
\newcommand{\weffl}{{w^*_l}}
\newcommand{\Pois}{\mathrm{Poisson}}
\newcommand{\dd}{\mathrm{d}}

\title{\boldmath A binned likelihood for stochastic models with imbalanced Monte Carlo samples}

\author[a]{Carlos A.~Arg\"uelles,}
\author[b]{Austin Schneider,}
\author[c]{and Tianlu Yuan}
\affiliation[a]{Department of Physics \& Laboratory for Particle Physics and Cosmology, Harvard University, Cambridge, MA 02138, USA}
\affiliation[b]{Department of Physics and Astronomy, Texas A\&M University, College Station, TX 77843, USA}
\affiliation[c]{Department of Physics and Wisconsin IceCube Particle Astrophysics Center,\\ University of Wisconsin--Madison, Madison, WI 53706, USA}
\emailAdd{carguelles@fas.harvard.edu}
\emailAdd{aschneider@tamu.edu}
\emailAdd{tyuan@icecube.wisc.edu}

\abstract{Binned likelihoods that account for the finite size of weighted Monte Carlo (MC) samples are commonly used in particle physics analyses where simulation is expensive. We show that when a bin receives contributions from several MC samples with different weight distributions, as when a well-simulated signal sits on a sparsely simulated background, marginalization-based likelihoods favor hypotheses that yield lower MC statistical uncertainties. An example is $\LEff$, which integrates the Poisson likelihood of the data over the posterior of the expected count, inferred from MC by the sum of weights, $\mu$,  and the sum of squared weights, $\sigma^2$, in the bin assuming a uniform prior. In one benchmark, the signal strength is overestimated by $19\%$ when the MC events are split evenly between signal and background, and by a factor of two when $90\%$ of the MC is dedicated to signal. The effect is due to a per-bin, data-independent factor $(1+\sigma^2/\mu)^{-1/2}$, which arises from the marginalization.
Here, we introduce a new likelihood, $\LMS$, as an alternative to $\LEff$ that corrects for this effect and improves coverage without additional computational cost. For a single MC sample of equal-weight events, it is exactly proportional to the profile likelihood proposed by Barlow and Beeston.
}


\begin{document}
%\linenumbers
\maketitle
\flushbottom

%======================================================================
\section{Introduction}
\label{sec:intro}

Monte Carlo (MC) simulation is a standard tool in particle physics to map hypotheses onto distributions of observables in complex experiments.
Typically, the MC is generated once and parameters of interest are then fitted to data by reweighting simulated events for each hypothesis~\cite{James:1980yn, Gazizov:2004va, Gainer:2014bta}.
For binned distributions, the expectation, $\mu$, and statistical variance, $\sigma^2$, in a bin with $m$ events is estimated by
\begin{equation}
\mu=\sum_{i=1}^m w_i,\qquad \sigma^2=\sum_{i=1}^m w_i^2,
\label{eq:musigma}
\end{equation}
where $w_i$ corresponds to a per-event weight.
This statistical uncertainty must be propagated into the likelihood whenever the MC sample size is not much greater than the data.

Several constructions exist to account for this MC statistical uncertainty. Barlow and Beeston~\cite{Barlow:1993dm} profile over per-bin nuisance parameters for the MC expectation of each simulated component, and Chirkin~\cite{Chirkin:2013lya} extended this to weighted MC with one nuisance parameter per simulated event.
Probabilistic treatments are another option which instead marginalize over the unknown expectation: Gl\"usenkamp convolved one gamma distribution per MC event~\cite{Glusenkamp:2017rlp}, and in Ref.~\cite{Arguelles:2019izp} the authors derived the effective likelihood $\LEff$.
The latter approximates the compound Poisson distribution (CPD) of the sum of weights with a scaled Poisson distribution (SPD), and integrates the Poisson likelihood of the data over the resulting gamma posterior of the underlying expectation, assuming a uniform prior.
$\LEff$ is analytic, depends on $\mu$ and $\sigma^2$ only, and was shown to give the best coverage among the methods tested in~\cite{Arguelles:2019izp}; it is implemented in public code~\cite{MCLLH, IceCube:2025yvq, the_mach3_collaboration_2026_22872814}.
It has since been used in neutrino-telescope~\cite{IceCube:2020phf, IceCube:2020tka, IceCubeCollaboration:2022tso, IceCubeCollaboration:2024nle, IceCube:2024pky, IceCube:2025wrv, IceCube:2020wum, IceCube:2025ary, IceCube:2025ewu, Abbasi:2025rmj, IceCube:2020fpi, IceCube:2020rnc, ICECUBE:2023gdv, IceCube:2022clp, Pedrajas:2025qbo} and accelerator-neutrino~\cite{MicroBooNE:2021sfa, MicroBooNE:2021nxr, MicroBooNE:2023foc, MiniBooNE:2022emn, CCM:2026ajr, T2K:2023smv, T2K:2026cqe} analyses, in detector studies~\cite{IceCube:2024csv, CCM:2025dbq}, in phenomenological studies~\cite{Schneider:2021wzs, Arguelles:2022lzs, Domi:2024muy, Chauhan:2024fas, Wang:2026qkv}, and in atomic physics~\cite{Weyland:2025bku}; it is also discussed in methodological work~\cite{IceCube:2018ikn, Dembinski:2022ios, Jesus-Valls:2024mbs, Alexe:2024smm, Chang:2025wjo}.
An in-depth discussion of different approaches to approximate the CPD is presented in Ref.~\cite{Glusenkamp:2019uir}.

In practice, analyses often contain multiple MC components.
Signal and background may be computationally more efficient to simulate separately, possibly with different statistical power. For example, in neutrino telescopes, dedicated neutrino signal simulation is cheap and plentiful, while atmospheric muon background is expensive and usually simulated with less lifetime than the data.
In such cases the per-event weights of the components can differ by orders of magnitude.
In this work, we show that with imbalanced MC samples the marginalization-based likelihoods in current use systematically move the fitted expectation toward the better-simulated components thereby possibly biasing the parameters of interest, these include $\LEff$ and the per-component convolution of Ref.~\cite{Glusenkamp:2019uir}.
We identify the origin of the bias and introduce a solution with $\LMS$, a closed-form replacement for $\LEff$ that uses the same per-bin inputs at the same computational cost.

This article is organized as follows.
In \cref{sec:problem} we review $\LEff$ and highlight some of its features.
In \cref{sec:origin} we derive a relationship between the profile and marginalization-based likelihoods and show how differences can arise between them.
In \cref{sec:fix} we introduce $\LMS$ by using a Jeffreys prior over the joint simulation and data probability space.
In \cref{sec:performance} we study point estimation, bias and coverage of $\LMS$ and other likelihoods in the toy experiment of Ref.~\cite{Arguelles:2019izp} and in a simplified two-component model.
Finally, in \cref{sec:conclusion} we conclude.
A summary of the likelihood formulas, including our main result, is given in \cref{app:formulas}. The analysis code as well as implementations of the likelihoods can be found in Ref.~\cite{MSLLH}.

%======================================================================
\section{The effective likelihood and its behavior}
\label{sec:problem}

Consider a single bin with $k$ observed events; bins are assumed independent and the full likelihood is a product over bins. The bin contains $m$ MC events with weights $w_i(\bm\theta)$, where $\bm\theta$ are the physics parameters. \Cref{eq:musigma} defines the expectation $\mu$ and its statistical variance $\sigma^2$. Typically, events in MC samples do not share the same $w_i$, and $\mu$ is thus an outcome of a CPD. Since it is often simpler to work with the summary quantities $\mu$ and $\sigma$, Refs.~\cite{Bohm:2013gla,Arguelles:2019izp} approximate the CPD by matching its first and second moments to those of a SPD with effective count $\meff$ all of weight $\weff$ such that $\mu=\weff\meff$ and $\sigma^2=\weff^2\meff$. 
We note that $\meff$ represents a (possibly non-integer) number of equal-weight events.\footnote{The first usage of $\meff$ in the literature is in Ref.~\cite{Kish:1965} and accordingly corresponds to Kish's effective sample size.} Taking $\meff$ to be drawn from a Poisson distribution with expectation $\nu$, the likelihood of the true expected counts underlying data, $\lambda=\nu \weff$, then follows as
\begin{equation}
\label{eq:lmc}
\LMC(\nu|\meff)=\frac{\nu^{\meff}e^{-\nu}}{\Gamma(\meff+1)}.
\end{equation}
Assuming a prior $\mathcal{P}(\lambda)$, the posterior of $\lambda$ given the MC is
\begin{equation}
\mathcal{P}(\lambda | \meff) = \frac{\LMC(\nu|\meff) \mathcal{P}(\lambda)}{\int_0^\infty \LMC(\nu'|\meff) \mathcal{P}(\lambda') \dd\lambda'}.
\label{eq:posterior}
\end{equation}
For $\mathcal{P}(\lambda)\propto\lambda^{a-1}e^{-b\lambda}$ this reduces to a gamma distribution, $\mathcal{G}(\lambda;\alpha,\beta)$, where
\begin{equation}
\alpha=\frac{\mu^2}{\sigma^2}+a,\quad\beta=\frac{\mu}{\sigma^2}+b.
\label{eq:alphabet}
\end{equation}
correspond to the shape and inverse-scale parameters, respectively. Marginalizing $\Pois(k;\lambda)$ over $\lambda$ gives the family of likelihoods of Ref.~\cite{Arguelles:2019izp},
\begin{equation}
\LGeneral(\bm\theta\,|\,k)=\int_0^\infty\frac{\lambda^ke^{-\lambda}}{k!}\,\mathcal{G}(\lambda;\alpha,\beta)\,\dd\lambda
=\frac{\beta^\alpha\,\Gamma(k+\alpha)}{k!\,(1+\beta)^{k+\alpha}\,\Gamma(\alpha)}.
\label{eq:lgeneral}
\end{equation}
The uniform prior, $a=1$ and $b=0$, defines the effective likelihood $\LEff(\bm\theta\,|\,k)$, and $a=b=0$ defines $\LMean(\bm\theta\,|\,k)$~\cite{Arguelles:2019izp}. When $b=0$, $a$ can be thought of as a pseudo-count added to $\meff$.

Now consider contributions to a bin from several components $j$, each described by its own MC set with $\mu_j=\sum_{i\in j}w_i$ and $\sigma_j^2=\sum_{i\in j}w_i^2$, the sums of \cref{eq:musigma} over the events of component $j$, with effective counts $\meffj=\mu_j^2/\sigma_j^2$ and effective weights $\weffj=\sigma_j^2/\mu_j=\mu_j/\meffj$.
The likelihood $\LGeneral$ then depends on $\mu=\sum_j \mu_j$ and $\sigma^2 = \sum_j \sigma_j^2$.
Consider two hypotheses that predict the same total $\mu=k$, but different $\mu_j$.
The data constrain only $\mu$ and cannot distinguish them, but a likelihood that accounts for the MC uncertainty can still prefer one of them.

\begin{figure}[t]
\centering
\includegraphics[width=\textwidth]{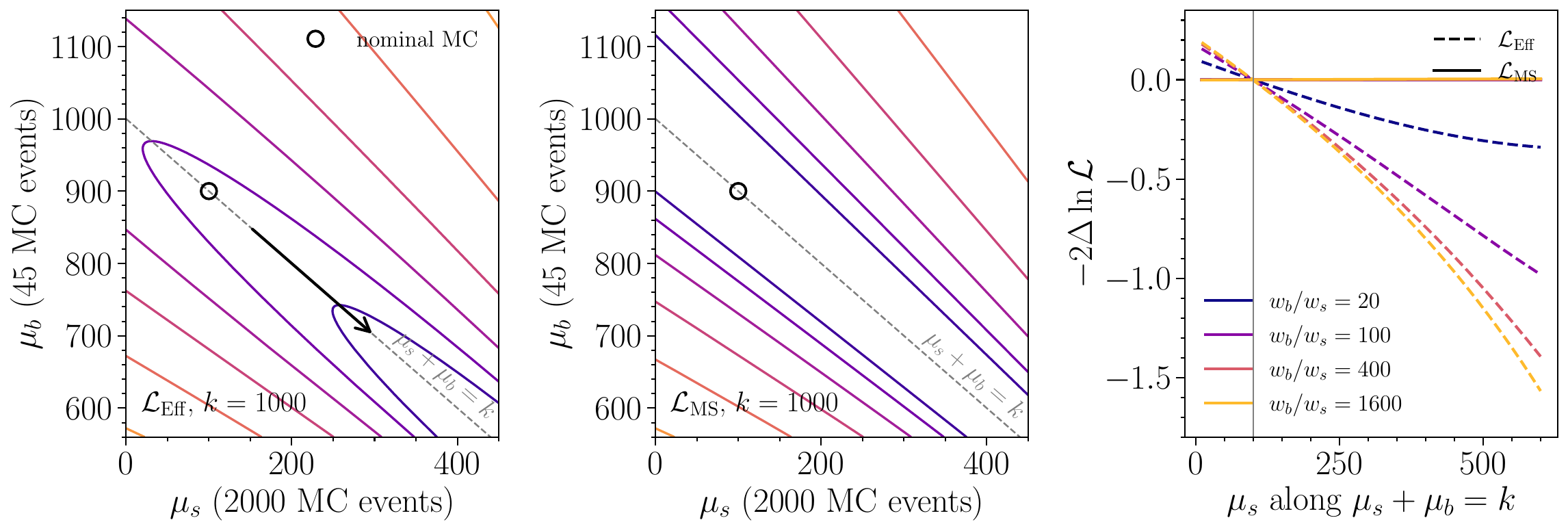}
\caption{\textbf{\textit{The Occam tilt.}} Left and center: contours of $-2\ln\mathcal{L}$ for one bin with $k=1000$ in the plane of $\mu_s$ and $\mu_b$, for $\LEff$ (left) from Ref.~\cite{Arguelles:2019izp} and for $\LMS$ (center) introduced in this work. Both panels use the same two MC sets of 2000 signal and 45 background events; $\mu_s$ and $\mu_b$ are varied by rescaling the weights of each set by a common factor. The open circle is the nominal MC prediction, with unscaled weights $w_s=0.05$ and $w_b=20$. The data only constrain $\mu_s+\mu_b$ (dashed line). Along it, $\LEff$ increases toward the signal component (arrow) up to its maximum at $\mu_s\approx980$, outside the plotted range, while $\LMS$ is flat. Right: $-2\Delta\ln\mathcal{L}$ is shown along the dashed line, for several weight ratios $w_b/w_s$ at the nominal MC prediction (vertical line); $\LEff$ (dashed) is tilted toward the signal component, $\LMS$ (solid) is flat.}
\label{fig:valley}
\end{figure}
As shown in \cref{fig:valley}, this is the case for $\LEff$. The illustration assumes a bin with $k=1000$ and two MC components, nominally a signal component with weights $w_s=0.05$ and a background component with weights $w_b=20$. Independently rescaling the weights of each component by a common factor allows us to vary $\mu_s$ and $\mu_b$. The iso-contours of $\LEff$ in the $(\mu_s,\mu_b)$ plane are elongated along the degenerate direction $\mu_s+\mu_b=k$.
However, the likelihood is tilted along this line towards larger contributions from the more accurately characterized subsample.
We call this the Occam tilt, as it is caused by the Occam factor of the marginalization derived in \cref{sec:origin}.
The tilt grows with weight ratio of the nominal MC predictions (right panel). 

Along $\mu=k$, for fixed effective counts as in \cref{fig:valley}, $\sigma^2$ is smallest and $\LEff$ largest when all effective weights are equal.
In a multi-bin fit with a small signal on top of a large background, the data may only weakly constrain the signal-background split.
The tilt may then introduce a systematic shift of the fitted signal strength toward the component with smaller weights.
This preference is not by itself a bias: $\LEff$ is the predictive probability of $k$ given the MC, and a smaller MC variance concentrates it more strongly around $\mu$.
However, $\sigma^2$ is an artifact of finite simulation, and we show that it can bias the estimates of $\bm\theta$ in the toy experiments of \cref{sec:performance}.

Since $\LEff$ groups all components into a single gamma distribution and retains only the totals $\mu$ and $\sigma^2$, a natural remedy might be to model each component separately.
The likelihood $\LGtwo$ of Ref.~\cite{Glusenkamp:2019uir} takes this approach, allowing non-uniform weights and convolving one gamma distribution per component,
\begin{equation}
\LGtwo(\bm\theta\,|\,k)=\int_0^\infty\frac{\lambda^ke^{-\lambda}}{k!}\,\big[\mathcal{G}(\lambda_1;\alpha_1,\beta_1)*\cdots*\mathcal{G}(\lambda_s;\alpha_s,\beta_s)\big](\lambda)\,\dd\lambda,
\label{eq:lg2}
\end{equation}
with $\alpha_j=\mu_j^2/\sigma_j^2$ and $\beta_j=\mu_j/\sigma_j^2$.
Nevertheless, as we show below, $\LGtwo$ carries the same tilt, which arises from the marginalization itself.

%======================================================================
\section{Origin of the likelihood tilt}
\label{sec:origin}

To discover where the tilt originates, we need to connect the marginalization of \cref{eq:lgeneral} to the profile likelihood construction in which the true but unknown expectations of the data and each MC component are treated as nuisance parameters.
Let $\nu_j$ be the true unknown expectation of the effective count $\meffj$ of MC component $j$.
The joint likelihood of data and MC in the bin is
\begin{equation}
\mathcal{L}(\bm\theta,\bm\nu)=\Pois\Big(k;\lambda=\sum_j\weffj\nu_j\Big)\prod_j\frac{\LMC(\nu_j|\meffj)}{\LMC(\meffj|\meffj)},
\label{eq:joint}
\end{equation}
so that each MC component is described by the saturated form of the SPD.
As $\meffj$ are not constants but instead depend on $\bm\theta$, the denominator terms ensure that the likelihood is only affected by the deviance between $\nu_j$ and $\meffj$. The same normalization to the saturated value is used in Ref.~\cite{Chirkin:2013lya}, where it is applied to the data term as well. \Cref{eq:joint} can be used in a modified Barlow--Beeston likelihood, $\LBB$ (\cref{tab:formulas}), with effective counts and weights in place of the raw number of MC events and their average weights; the two coincide when the weights within each component are equal~\cite{Barlow:1993dm}. The parameters $\bm \nu$ are typically treated as nuisance parameters and can be profiled or, assuming some prior $\mathcal{P}(\bm\nu)$ and \cref{eq:posterior}, marginalized over as discussed in \cref{sec:problem}.

In the case of the latter, we need to substitute the properly normalized posteriors $\mathcal{P}(\lambda_j|\meffj)$ of \cref{eq:posterior} in place of the product terms in \cref{eq:joint}. Since $\lambda=\sum_j\weffj\nu_j$, the integral over $\lambda$ proceeds as a convolution over the posteriors as in \cref{eq:lg2},
\begin{equation}
\begin{aligned}
&\int_0^\infty\Pois(k;\lambda)\,\big[\mathcal{P}(\lambda_1|m^*_1)*\cdots*\mathcal{P}(\lambda_s|m^*_s)\big](\lambda)\,\dd\lambda\\
&\quad=\int\mathcal{L}(\bm\theta,\bm\nu)\prod_j\frac{\LMC(\meffj|\meffj)\,\mathcal{P}(\nu_j)}{\int_0^\infty\LMC(\nu_j'|\meffj)\,\mathcal{P}(\nu_j')\,\dd\nu_j'}\,\dd\bm\nu.
\end{aligned}
\label{eq:connection}
\end{equation}
Assuming the prior varies slowly over the width of $\LMC$, Laplace's method~\cite{Tierney:1986} applied to the normalizations around $\nu_j'=\meffj$ gives
\begin{equation}
\int_0^\infty\LMC(\nu_j'|\meffj)\,\mathcal{P}(\nu_j')\,\dd\nu_j'\approx\sqrt{2\pi\meffj}\,\LMC(\meffj|\meffj)\,\mathcal{P}(\meffj).
\label{eq:norm}
\end{equation}
Substituting into the logarithm of \cref{eq:connection} and applying Laplace's method again around the maximum $\hat{\bm\nu}_{\bm\theta}$ of $\mathcal{L}$ at fixed $\bm\theta$ yields
\begin{equation}
\begin{aligned}
&\ln\int\mathcal{L}(\bm\theta,\bm\nu)\prod_j\frac{\mathcal{P}(\nu_j)}{\sqrt{2\pi\meffj}\,\mathcal{P}(\meffj)}\,\dd\bm\nu \\
&\quad=\ln\mathcal{L}(\bm\theta,\hat{\bm\nu}_{\bm\theta})-\frac12\ln\Big[\det H_{\nu\nu}(\bm\theta,\hat{\bm\nu}_{\bm\theta})\prod_j\meffj\Big]+\sum_j\ln\frac{\mathcal{P}(\hat{\nu}_{\bm \theta,j})}{\mathcal{P}(\meffj)}+\mathcal{O}\left(\frac{1}{\min_j\meffj}\right),
\end{aligned}
\label{eq:laplace}
\end{equation}
where $H_{\nu\nu}=-\partial^2\ln\mathcal{L}/\partial\bm\nu\,\partial\bm\nu^{\mathsf T}$ is the negative Hessian, or observed information of the MC expectations.

The logarithm of \cref{eq:joint} is, up to terms independent of $\bm\nu$,
\begin{equation}
\ln\mathcal{L}=k\ln\lambda-\lambda+\sum_j\big(\meffj\ln\nu_j-\nu_j\big)+\textmd{const.},
\end{equation}
so its second derivatives are
\begin{equation}
-\frac{\partial^2\ln\mathcal{L}}{\partial\nu_j\,\partial\nu_l}=\frac{\meffj}{\nu_j^2}\,\delta_{jl}+\frac{k\,\weffj\weffl}{\lambda^2}.
\end{equation}
$H_{\nu\nu}$ depends on the observed $k$ and $\meffj$. Its expectation under the model, $\mathrm{E}[k]=\lambda$ and $\mathrm{E}[\meffj]=\nu_j$, is the Fisher information
\begin{equation}
I_{\nu\nu}=D+\frac{\bm w^*\bm w^{*\mathsf T}}{\lambda},\qquad D=\mathrm{diag}(1/\nu_j),
\end{equation}
where $\bm w^*$ is the vector over $\weffj$. To leading order we may replace $H_{\nu\nu}$ by $I_{\nu\nu}$, which does not depend on the data and therefore can be compensated by a prior. By the matrix determinant lemma,
\begin{equation}
\det I_{\nu\nu}=\prod_j\nu_j^{-1}\left(1+\frac{\sum_l\weffl^2\nu_l}{\lambda}\right).
\end{equation}
\Cref{eq:laplace} requires the determinant at $\hat{\bm\nu}_{\bm\theta}$. Since the tilt is a preference between hypotheses with the same $\mu(\bm\theta)=k$, we evaluate it for such $\bm\theta$, for which $\hat\nu_j=\meffj$ and $\hat\lambda=\mu$, so that
\begin{equation}
\det I_{\nu\nu}=\prod_j\meffj^{-1}\left(1+\frac{\sigma^2(\bm\theta)}{\mu(\bm\theta)}\right),
\label{eq:det}
\end{equation}
with the \emph{total} bin quantities of \cref{eq:musigma}.
\Cref{eq:det} holds on the line $\mu=k$, and serves as an approximation away from it.

Relative to the joint likelihood of \cref{eq:joint}, the second term\footnote{Combined with the third term it is the Bayesian Occam factor~\cite{MacKay:1992} of the MC nuisance parameters, divided by that of the normalizations in \cref{eq:connection}.} of the Laplace approximation to the marginalized likelihood in \cref{eq:laplace} has an additional multiplicative factor of $(1+\sigma^2/\mu)^{-1/2}$.
This factor corresponds to the posterior uncertainty of $\lambda$ from the combined measurements of MC and data, relative to that of MC alone. To see this, note that the MC determines $\lambda$ with variance $\sigma^2$, the data with variance $\mu$, and both together with variance $(1/\sigma^2+1/\mu)^{-1}$, whose ratio to $\sigma^2$ is $(1+\sigma^2/\mu)^{-1}$. 
The factor can also be interpreted as the peak height of the predictive distribution of $k$, with variance $\mu+\sigma^2$, relative to that of a Poisson distribution with variance $\mu$.

Along $\mu=k$, the third term of \cref{eq:laplace} vanishes and the first reduces to $\ln\Pois(k;k)$ for all $\bm \theta$, so the second term dominates the marginalized likelihood. Since $\sigma^2=\sum_j\mu_j\weffj$, preference is given to hypotheses that assign more of $\mu$ to the components with smaller weights, which induces the tilt of \cref{fig:valley}.
In this form it is clear that the tilt exists regardless of whether the components are integrated separately, as in $\LGtwo$, or grouped, as in $\LGeneral$.

%======================================================================
\section{A marginal likelihood with the Jeffreys prior}
\label{sec:fix}

\Cref{eq:laplace} shows that the tilt arises because the same prior is used in the marginalization as in \cref{eq:norm}. Instead, it is necessary to preserve the Jeffreys prior of \cref{eq:joint} at fixed $\bm\theta$, $\mathcal{P}(\bm\nu\,|\,\bm\theta)=\sqrt{\det I_{\nu\nu}(\bm\theta,\bm\nu)}$, such that its contribution to \cref{eq:laplace} cancels the second term. The marginal likelihood then reduces at leading order to the profile likelihood $\mathcal{L}(\bm\theta,\hat{\bm\nu}_{\bm\theta})=\LBB$.

Applying the analogous prior to $\LGeneral$ described in \cref{eq:lgeneral} gives a closed form result in terms of the total-bin quantities.
In \cref{eq:lgeneral}, the MC enters through $\LMC(\nu=\lambda/\weff|\meff)$; its Fisher information about $\lambda$ is $1/(\weff\lambda)$.
The Jeffreys prior of the MC model alone is therefore $\propto\lambda^{-1/2}$, equivalent to setting $a=\tfrac12$ in \cref{eq:alphabet}.
Because the data add information, including $\Pois(k;\lambda)$ raises the information to $(1+\weff)/(\weff\lambda)$, and the Jeffreys prior of the joint model is thus larger by the $\bm\theta$-dependent factor $\sqrt{1+\weff}=\sqrt{1+\sigma^2/\mu}$. The posterior of $\lambda$ given the MC under the joint Jeffreys prior, normalized with the Jeffreys prior of the MC alone, is then
\begin{equation}
\mathcal{P}(\lambda\,|\,\bm\theta)=\sqrt{1+\frac{\sigma^2}{\mu}}\;\mathcal{G}\Big(\lambda;\frac{\mu^2}{\sigma^2}+\frac12,\frac{\mu}{\sigma^2}\Big).
\label{eq:jeffreys}
\end{equation}
Using it in \cref{eq:lgeneral} in place of $\mathcal{G}(\lambda;\alpha,\beta)$ defines the multi-sample likelihood
\begin{equation}
\boxed{\LMS(\bm\theta\,|\,k)=\frac{\beta^\alpha\,\Gamma(k+\alpha)}{k!\,(1+\beta)^{k+\alpha}\,\Gamma(\alpha)}\,\sqrt{1+\frac{1}{\beta}},\qquad\alpha=\frac{\mu^2}{\sigma^2}+\frac12,\quad\beta=\frac{\mu}{\sigma^2},}
\label{eq:lms}
\end{equation}
so named because it adapts $\LEff$ to handle multiple MC samples of different statistical power. \Cref{eq:lms}, together with \cref{eq:musigma}, is the main result of this work.

For a single component, \cref{eq:lms} has $\alpha=\meff+\tfrac12$, $\beta=1/\weff$ and becomes
\begin{equation}
\LMS(\bm\theta\,|\,k)=\frac{\Gamma(k+\meff+\frac12)}{k!\,\Gamma(\meff+\frac12)}\,\frac{\weff^k}{(1+\weff)^{k+\meff}},
\label{eq:identity}
\end{equation}
and is proportional to the profile of $\Pois(k;\weff\nu) \LMC(\nu|\meff)$ over $\nu$, attained at $\hat\nu=(k+\meff)/(1+\weff)$, with their ratio depending only on $k$ and $\meff$. They are therefore proportional as functions of the physics parameters whenever $\meff=\mu^2/\sigma^2$ does not depend on them, as for parameters that only rescale the weights, such as normalizations.
Parameters that change the shape of the weight distribution within the bin also change $\meff$, and the proportionality then holds only approximately.

For several components, the joint Jeffreys prior depends on $\bm\nu$ and enters \cref{eq:laplace} at the data-dependent maximum $\hat{\bm\nu}_{\bm\theta}$. $\LMS$ instead approximates it at the MC estimates $\nu_j=\meffj$, resulting in $\sqrt{1+\sigma^2/\mu}$ as shown in \cref{eq:det}. The two coincide on the line $\mu=k$, so there the tilt is removed at leading order. As shown in \cref{fig:valley}, $\LMS$ (like $\LBB$) does not exhibit the tilt of $\LEff$ along the degenerate direction.

As $\sum_j\mu_j=\mu$ and $\sum_j\sigma_j^2=\sigma^2$, \cref{eq:lms} requires only the total $\sum_iw_i$ and $\sum_iw_i^2$ in the bin.
Its computational cost is that of $\LEff$ plus one logarithm, whereas $\LBB$ requires per-component sums and an iterative solution in every bin, and $\LGtwo$ a convolution recursion whose cost grows as $\mathcal{O}(k^2)$~\cite{Glusenkamp:2019uir}.
It can be used for maximum-likelihood estimation and likelihood-ratio tests, and also directly in Bayesian analyses.\footnote{Since $\LGeneral$ with $a=\tfrac12$ is a normalized distribution of $k$, $\pi(\bm\theta)\prod\LMS$, with the product over bins, is the posterior of that model under the prior $\pi(\bm\theta)\prod\sqrt{1+\sigma^2/\mu}$.}
Finally, increasing the MC statistics drives the effective weight $\sigma^2/\mu$ to zero, so $\LMS$ converges to the Poisson likelihood in absolute value (c.f.~discussion in Ref.~\cite{Arguelles:2019izp}).

%======================================================================
\section{Example and performance}
\label{sec:performance}

%----------------------------------------------------------------------
% \subsection{Setup}

We tested the likelihoods discussed in the preceding sections on two toy experiments. \Cref{sec:benchmark} uses the benchmark of Ref.~\cite{Arguelles:2019izp}, extended to include additional parameters. \Cref{sec:twotoy} tests a simplified version of that benchmark, which fits only two normalization factors and isolates the mechanism of \cref{sec:origin}.
The likelihoods tested are summarized in \cref{tab:formulas}. These include
 $\LAdHoc$, the Poisson likelihood with $\lambda=\mu$; the modified $\chimod$; the modified Barlow--Beeston likelihood $\LBB$~\cite{Barlow:1993dm}; $\LMean$ and $\LEff$ of Ref.~\cite{Arguelles:2019izp}; the per-component convolution $\LGtwo$ of Ref.~\cite{Glusenkamp:2019uir}, \cref{eq:lg2}; and $\LMS$, \cref{eq:lms}.
Our $\LBB$ is the profile of \cref{eq:joint}. It differs from the original formulation~\cite{Barlow:1993dm} and that tested in Ref.~\cite{Arguelles:2019izp} by using the effective weight and counts instead of raw MC counts and average weights. It also differs from the extension of Ref.~\cite{Chirkin:2013lya}, which assigns a nuisance parameter to each MC event; the two coincide when the weights within each component are equal. The modification allows $\LBB$ to use the same MC information as the other likelihoods and to differ from $\LMS$ only in profiling instead of marginalizing

We perform two kinds of tests on both toys. In fits using \emph{expected inputs}, the data and the MC bin contents are replaced by their expectations, with the data rounded to integers, while the MC variances remain those of the finite sample. These inputs form the Asimov dataset~\cite{Cowan:2010js} of the joint model~\eqref{eq:joint}, whose maximum-likelihood estimates return the true parameters, and $\LAdHoc$, $\chimod$, and $\LBB$ recover the true parameters exactly. The relative offset of the fitted signal normalization $\Phi$ from its true value $\Phi_t$ at these inputs, $\hat\Phi/\Phi_t-1$, is therefore caused only by the treatment of the MC uncertainty and is free of pulls due to statistical fluctuations.

In fits using an ensemble of \emph{pseudo-experiments}, we generate independent realizations of MC and data, 500 per configuration for the benchmark study and 2000 for the two-component toy, fit parameters of interest, and report the coverage and mean bias.
For the coverage we compute the test statistic $\mathcal{TS}=-2\ln[\mathcal{L}(\bm\theta_{\rm true})/\mathcal{L}(\hat{\bm\theta})]$.
A pseudo-experiment covers $\bm\theta_{\rm true}$ at level $p$ if $\mathcal{TS}<I(p;d)$, the inverse of the $\chi^2$ cumulative distribution with $d$ degrees of freedom (number of fit parameters), as in Ref.~\cite{Arguelles:2019izp}.

%----------------------------------------------------------------------
\subsection{Benchmark toy experiment}
\label{sec:benchmark}

The benchmark follows the setup of Ref.~\cite{Arguelles:2019izp}.
A Gaussian signal of mode $\Omega_t=125\,\mathrm{GeV}$, width $2\,\mathrm{GeV}$ and normalization $\Phi_t=5013$ sits on a background falling as $(E_t/100\,\mathrm{GeV})^{-3.07}$, where the subscript $t$ marks true values and $E_t$ is the true energy.
Events are observed in 30 bins of reconstructed energy between 100 and $160\,\mathrm{GeV}$ after a 3\% (signal) and 5\% (background) energy smearing.
The MC for the background (signal) is sampled from an $E_t^{-2}$ ($E_t^{-1}$) spectrum, and both are reweighted event by event.
We change two things with respect to Ref.~\cite{Arguelles:2019izp}: the fraction $f_s$ of the total MC budget $\NMC$ spent on signal is varied (the original study used $f_s=0.5$) and we optionally fit the background normalization, $\Phi^b$, in addition to $\Phi$ and $\Omega$. The fit is restricted to $0.01\le\Phi/\Phi_t\le5$, $115\le\Omega\le135,\mathrm{GeV}$ and $0.5\le\Phi^b/\Phi^b_t\le2$. In the expected-input fits, the MC bin contents are estimated from a separate sample of $10^6$ generated events per component, with the sums of squared weights scaled to those of the $f_s\NMC$ signal and $(1-f_s)\NMC$ background events, and the data are their sum at the true parameters, rounded to integers.

\begin{figure}[t]
\centering
\includegraphics[width=0.95\textwidth]{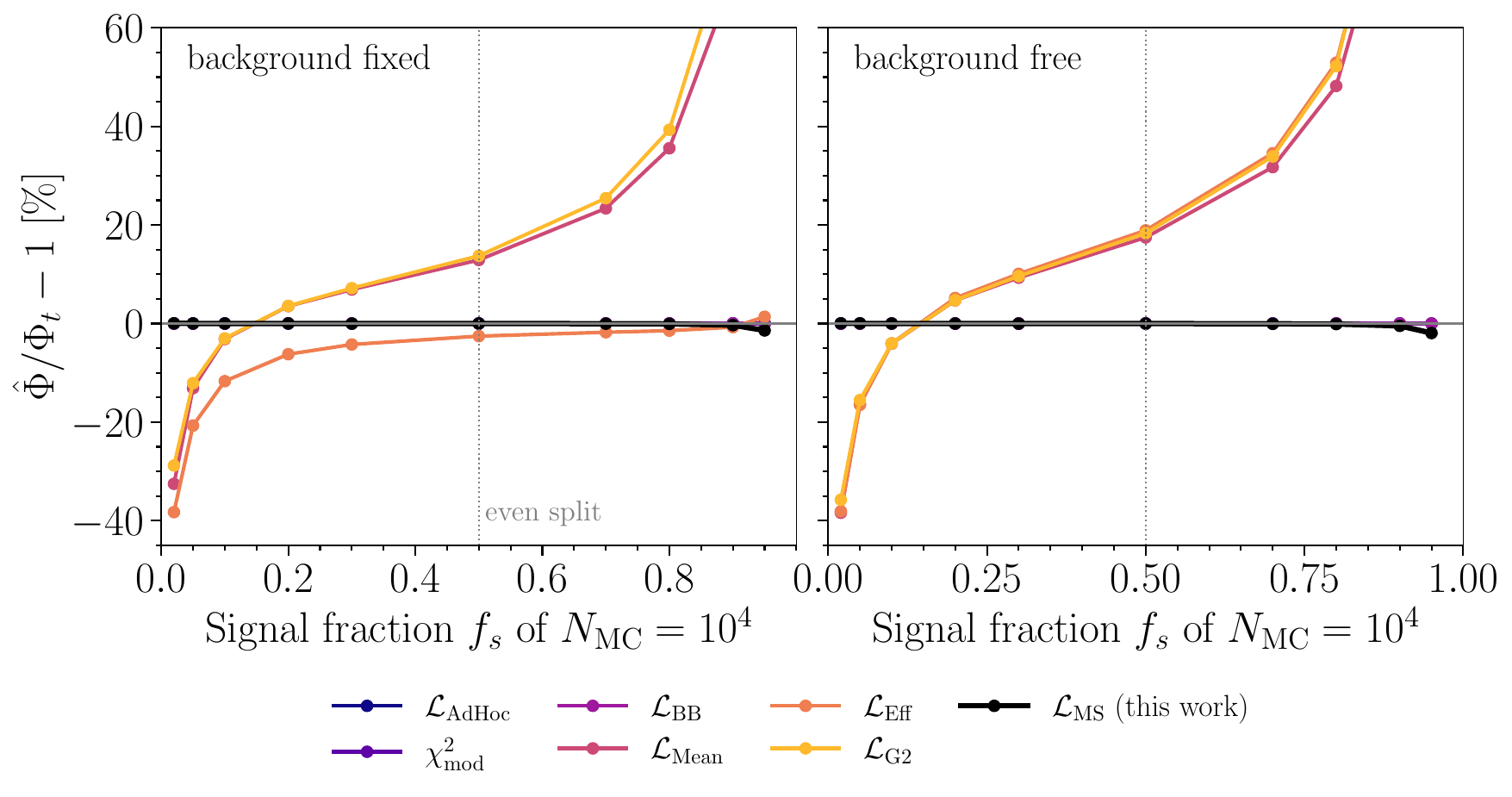}
\caption{\textbf{\textit{Dependence on the MC budget split.}} Relative offset, $\hat\Phi/\Phi_t-1$, of the fitted signal normalization in fits to the expected inputs of the benchmark study with $\NMC=10^4$, as a function of the fraction $f_s$ of MC events spent on signal. Left: $\Phi$ and $\Omega$ are fitted with the background normalization fixed, as in Ref.~\cite{Arguelles:2019izp}; right: $\Phi$, $\Omega$ and $\Phi^b$ are fitted. $\LAdHoc$, $\chimod$ and $\LBB$ are exact at the expected inputs by construction and lie under the $\LMS$ curve. The dotted line marks the even split used in Ref.~\cite{Arguelles:2019izp}.}
\label{fig:split}
\end{figure}

\Cref{fig:split} shows $\hat\Phi/\Phi_t-1$ for the expected-input fits as a function of $f_s$.
Even with $\Phi^b$ fixed (left panel), as in Ref.~\cite{Arguelles:2019izp}, the Occam tilt is active: increasing the signal raises $\mu$ at nearly constant, background-dominated $\sigma^2$, so that $\sigma^2/\mu$ decreases.
Both $\LMean$ and $\LGtwo$ overestimate $\Phi$ by about 13\% at $f_s=0.5$, increasing with $f_s$.
For $\LEff$, the $a=1$ pseudo-count offset has the opposite sign and compensates, deviating by $-2.6\%$ at $f_s=0.5$; this is why the effect was not apparent in the original benchmark.
With the background free (right panel), all three bias $\Phi$ in the same direction as a function of $f_s$; $\LEff$ overestimates $\Phi$ by 19\% at $f_s=0.5$ and by 103\% at $f_s=0.9$. In contrast, $\LMS$ is within 0.5\% of the truth for $f_s\le0.9$ in both cases and within 2\% at $f_s=0.95$.

\begin{table}[ht]
\centering
\small
\setlength{\tabcolsep}{4pt}
\begin{tabular}{lrrrrrrrrr}
\toprule
Configuration & $w_b/w_s$ & $\LAdHoc$ & $\chimod$ & $\LBB$ & $\LMean$ & $\LEff$ & $\LGtwo$ & $\LMS$ & stat.\\
\midrule
\multicolumn{10}{l}{\textit{Benchmark}: $\NMC$, $f_s$}\\
\quad $10^4$, $0.5$ & -- & $+38.5$ & $+23.2$ & $+26.2$ & $+42.3$ & $+43.1$ & $+42.9$ & $+26.2$ & $2.7$\\
\quad $10^4$, $0.9$ & -- & $+163.0$ & $+92.7$ & $+95.6$ & $+188.3$ & $+190.3$ & $+190.4$ & $+95.1$ & $5.7$\\
\quad $10^5$, $0.5$ & -- & $+3.5$ & $+1.7$ & $+2.1$ & $+4.0$ & $+4.1$ & $+4.0$ & $+2.2$ & $1.0$\\
\quad $10^5$, $0.9$ & -- & $+23.8$ & $+14.0$ & $+15.9$ & $+26.6$ & $+27.4$ & $+26.8$ & $+16.3$ & $2.0$\\
\midrule
\multicolumn{10}{l}{\textit{Two-component toy}: $n_s/n_b$}\\
\quad $10^5/300$ & $3333$ & $+9.1$ & $-6.9$ & $-0.6$ & $+14.6$ & $+18.7$ & $+15.9$ & $+3.2$ & $0.7$\\
\quad $10^5/10^3$ & $1000$ & $+3.1$ & $-1.3$ & $+0.1$ & $+4.8$ & $+6.4$ & $+5.2$ & $+1.2$ & $0.3$\\
\quad $10^5/10^4$ & $100$ & $+0.3$ & $-0.1$ & $0.0$ & $+0.5$ & $+0.6$ & $+0.5$ & $+0.1$ & $0.1$\\
\quad $10^5/10^5$ & $10$ & $+0.2$ & $+0.2$ & $+0.2$ & $+0.2$ & $+0.3$ & $+0.2$ & $+0.2$ & $0.1$\\
\quad $10^2/10^3$ & $1$ & $+0.6$ & $-0.7$ & $+0.6$ & $+0.6$ & $+0.4$ & $+0.6$ & $+0.6$ & $0.4$\\
\quad $300/10^5$ & $0.03$ & $-0.4$ & $+1.5$ & $+0.6$ & $-0.3$ & $-0.8$ & $-0.1$ & $+1.1$ & $0.2$\\
\quad $10^2/10^5$ & $0.01$ & $-2.0$ & $+5.1$ & $+0.6$ & $-1.1$ & $-2.7$ & $-0.7$ & $+3.5$ & $0.3$\\
\bottomrule
\end{tabular}
\caption{\textbf{\textit{Ensemble bias.}} Mean of $\hat\Phi/\Phi_t-1$, in percent, evaluated over ensembles of 500 (benchmark) or 2000 (two-component toy) pseudo-experiments. The background normalization is fitted in both cases. For the two-component toy, $w_b/w_s=10\,n_s/n_b$. The last column is the statistical uncertainty of the mean, the largest among the likelihoods in that row.}
\label{tab:biasens}
\end{table}
The top rows of \cref{tab:biasens} shows ensemble results from pseudo-experiments with free $\Phi^b$. All likelihoods show a common positive bias that is also present for $\LAdHoc$ and that decreases rapidly with $\NMC$.
With $\NMC=10^4$ the background MC fluctuates by $\sim1000$ events per bin, comparable to the signal itself, and the free peak position allows the fit to follow these fluctuations.
On top of this common component, $\LEff$, $\LMean$, and $\LGtwo$ carry the additional bias from the Occam tilt.
The common component (around $+95\%$) is large and is not removed by any of the likelihoods studied here; it is a property of templates with $\mathcal{O}(10)$ MC events per bin and a free peak position, not of the per-bin likelihood.
Increasing $\NMC=10^5$ all MC-aware likelihoods agree within 2.5\% at $f_s=0.5$ .

The last two panels of \cref{fig:coverage} compare coverage from the ensemble results. At $\NMC=10^4$ and $f_s=0.9$, $\LEff$ covers the true parameters in only 26\% of the pseudo-experiments at the nominal $68.3\%$ level, while $\LMS$ raises this to $76.8\%$, and $\LBB$ is at $75.0\%$. We have not fully established the origin of this slight overcoverage. At $\NMC=10^4$ part of it is due to fits that remain in a local minimum of the peak position near the true value or that end at a boundary of the allowed $\Omega$ range.

%----------------------------------------------------------------------
\subsection{Two-component toy model}
\label{sec:twotoy}

This toy model is a simplified version of the benchmark of \cref{sec:benchmark}. It uses the same 30 bins between 100 and $160\,\mathrm{GeV}$, the same background spectrum and signal peak position, but no energy smearing. The MC of each component is drawn from its true distribution, and its sample size is the setting that is varied, with $n_s$ signal and $n_b$ background MC events, each between $10^2$ and $10^5$. All MC events of a component carry the same weight, $w_s=2000/n_s$ and $w_b=20000/n_b$, in every bin, so the weight ratio $w_b/w_s$ is set directly by $n_s$ and $n_b$. Only the signal and background normalizations, $\Phi$ and $\Phi^b$, are fitted; they rescale the weights while keeping the effective counts constant.

\begin{figure}[t]
\centering
\includegraphics[width=\textwidth]{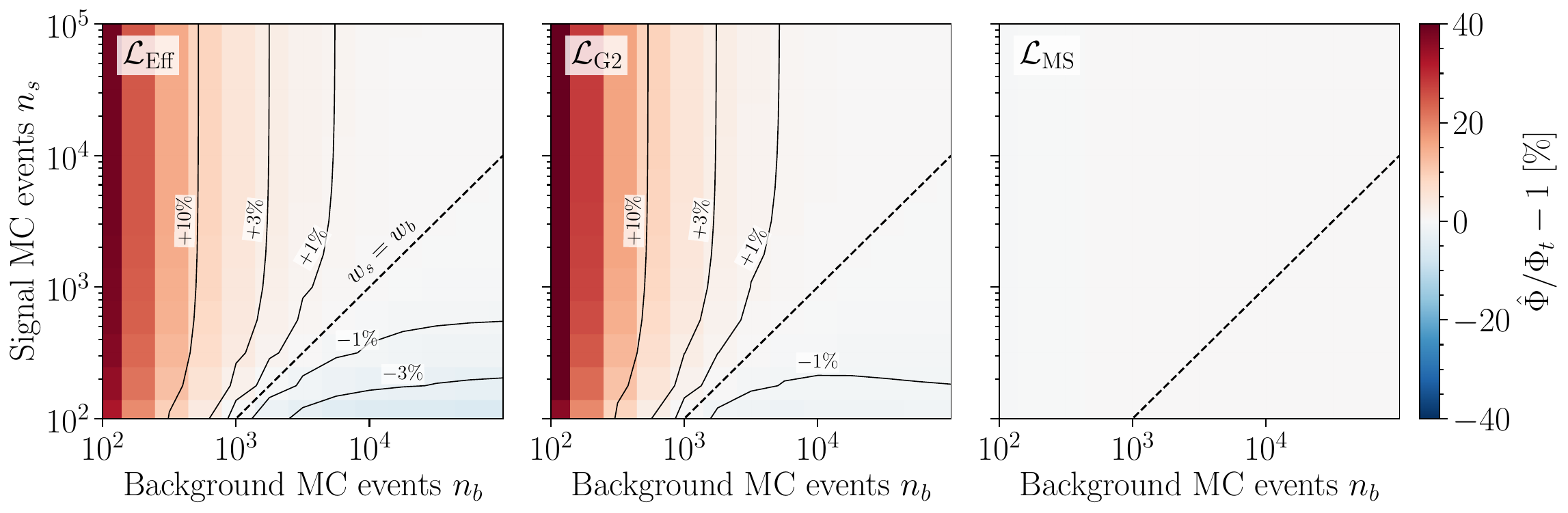}
\caption{\textbf{\textit{Fitted signal normalization over the MC statistics plane.}} Relative offsets, $\hat\Phi/\Phi_t-1$, from expected-input fits in the two-component toy as a function of the number of signal and background MC events, for $\LEff$ (left), the per-component convolution $\LGtwo$ (center), and $\LMS$ (right). The dashed line marks equal per-event weights. The solid contours indicate levels of constant relative offsets. $\LAdHoc$ and $\LBB$ are not shown; at these inputs they return the true parameters by construction.}
\label{fig:biasmap}
\end{figure}

For the expected-input fits, the relative offset $\hat\Phi/\Phi_t-1$ over the full range of MC statistics is shown in \cref{fig:biasmap}.
For $\LEff$ it reaches $+39\%$ at $n_s=10^5$, $n_b=100$, and changes sign across the line $w_s=w_b$, where it vanishes.
$\LGtwo$ behaves in the same way, with $+47\%$ at the same point, confirming that treating components separately does not remove the effect.
$\LMS$ is within 0.4\% of the truth over the whole plane.

The lower rows of \cref{tab:biasens} lists the mean bias on the signal normalization from ensembles of pseudo-experiment fits; unlike the expected inputs, these numbers include effects due to MC and data fluctuations.
With sparse background MC ($n_s/n_b=10^5/300$), $\LEff$, $\LMean$ and $\LGtwo$ overestimate the signal by 19\%, 15\% and 16\%, and $\LAdHoc$, which ignores the MC uncertainty, by 9\%. For this case, $\LMS$ reduces the bias to $3.2\pm0.7\%$ and $\LBB$ to $-0.6\pm0.6\%$.
With sparse signal MC the offsets change sign and are at the few-percent level for all likelihoods. For equal weights, $w_b=w_s$, all MC-aware likelihoods are unbiased.

\begin{figure}[t]
\centering
\includegraphics[width=\textwidth]{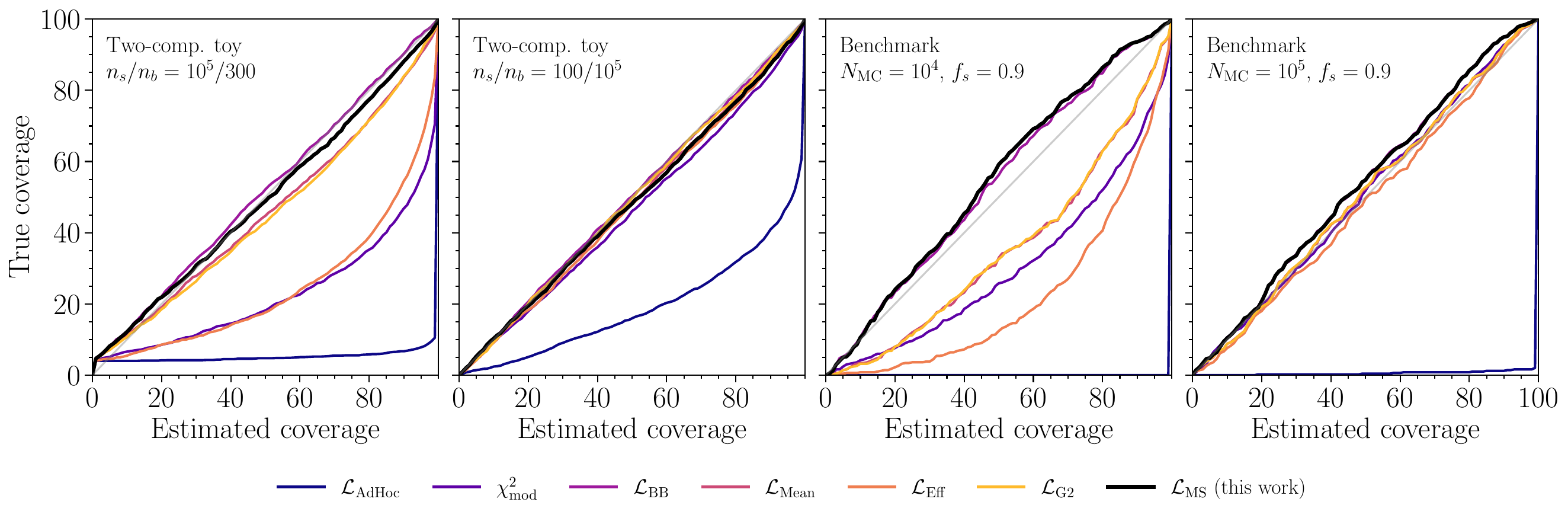}
\caption{\textbf{\textit{Coverage properties.}} True coverage of Wilks' confidence regions as a function of the estimated coverage, for the two-component toy with sparse background (first panel) and sparse signal (second) MC, and for the benchmark with free background and 90\% of the MC spent on signal (third and fourth). The gray diagonal indicates perfect coverage.}
\label{fig:coverage}
\end{figure}
The coverage is shown in the first two panels of \cref{fig:coverage}. $\LAdHoc$ severely undercovers whenever the MC is limited.
With sparse background MC ($n_s/n_b=10^5/300$), $\LEff$ covers the true parameters in only 29\% of the pseudo-experiments at the nominal 68.3\% level, while $\LMean$ and $\LGtwo$ exhibit some undercoverage as well. In both cases, $\LMS$ and $\LBB$ are seen to cover the true parameter to within a few percentage points.

%======================================================================
\section{Conclusion}
\label{sec:conclusion}

The use of weighted MC to estimate expected event counts is standard practice in particle physics, and there are several approaches to propagate its finite statistics into binned likelihoods. For each bin, marginalization-based likelihoods that assume a prior independent of the physics parameters carry, relative to the Barlow--Beeston profile likelihood, a factor of $(1+\sigma^2/\mu)^{-1/2}$ at leading order. These include the effective likelihood $\LEff$ of Ref.~\cite{Arguelles:2019izp} and the per-component convolution of Ref.~\cite{Glusenkamp:2019uir}. When multiple MC components with different per-event weights contribute to a bin, this Occam factor systematically moves the fitted expectation toward the better-simulated component. In the benchmark of Ref.~\cite{Arguelles:2019izp}, with a floating background normalization, it inflates the signal strength by 19\% for an even split of the MC budget and by a factor of two for a 90/10 split.
It also degrades the coverage of confidence regions.

Here, we have introduced the closed-form multi-sample likelihood, $\LMS$, in \cref{eq:lms},
which depends on the same per-bin sums $\mu = \sum_iw_i$ and $\sigma^2 = \sum_iw_i^2$ as $\LEff$ and requires no separate treatment of the components.
It has essentially the same computational cost as $\LEff$, and converges to the Poisson likelihood in the limit of large MC statistics.
For a single MC component, or for components with a common weight, $\LMS$ is proportional to the profile likelihood, and is exact when the parameters of interest do not alter the effective number of MC events. For unequal weights $\LMS$ approximates the per-component profile likelihood.
Being obtained by marginalization rather than optimization, it can be used both for maximum-likelihood estimation and directly in Bayesian analyses, where, unlike $\LBB$, it requires neither per-bin nuisance parameters nor an inner optimization loop. Unlike the per-component alternatives, its computational cost does not grow with the number of observed events or MC components.

\acknowledgments
We thank Pavel Zhelnin for bringing this problem in the likelihood to our attention and Thorsten Glüsenkamp for providing a careful reading and helpful comments.
C.A.A.\ dedicates this work to the memory of Sir Patrick Stewart, whose portrayal of Jean-Luc Picard inspired their curiosity and sense of possibility. ``Make it so.''
C.A.A.\ are supported by the Faculty of Arts and Sciences of Harvard University, the National Science Foundation (NSF, CAREER Grant \#2239795), the John Templeton Foundation (Grant \#63651), the Research Corporation for Science Advancement, and the David \& Lucile Packard Foundation.
A.S. is supported by Texas A\&M University.
T.Y.\ is supported in part by NSF grants PHY-2513077 and IIS-2435532, and by the University of Wisconsin, Office of the Vice Chancellor for Research with funding from the Wisconsin Alumni Research Foundation.

\paragraph{Use of AI.} This manuscript was prepared with the assistance of an AI system (Claude Opus 5.5, Anthropic). The AI system drafted an earlier version of the manuscript, wrote the analysis and plotting code, and carried out the numerical studies.
It built on code previously written by the authors for Ref.~\cite{Arguelles:2019izp}, including the MCLLH implementation~\cite{MCLLH} and the toy-experiment code of that work. The authors directed the study, revised and restructured the manuscript, reviewed the derivations and results, and take full responsibility for the contents of this article.

%======================================================================
\newpage
\appendix
\crefalias{section}{appendix}

\section{Summary of likelihood formulas}
\label{app:formulas}

\Cref{tab:formulas} summarizes the various likelihoods discussed and tested in this paper.

\begin{table}[htp]
\centering
\renewcommand{\arraystretch}{2.1}
\begin{tabular}{l|c}
\toprule
Parameters & $\mu\equiv\sum_{i=1}^mw_i$,\quad $\sigma^2\equiv\sum_{i=1}^mw_i^2$;\quad per component $j$: $\mu_j$, $\sigma_j^2$\\
\midrule
$\LAdHoc$ & $\dfrac{\mu^ke^{-\mu}}{k!}$\\
$\chimod$ & $\dfrac{(k-\mu)^2}{\mu+\sigma^2}$\\
$\LBB$ & $\underset{\{\nu_j\}}{\rm max}\left\{\dfrac{\lambda^ke^{-\lambda}}{k!}\prod_j \dfrac{\LMC(\nu_j|\meffj)}{\LMC(\meffj|\meffj)}\right\}$,\quad $\lambda=\sum_j\weffj\nu_j$\\
$\LGtwo$ & $\displaystyle\sum_{k_1+\dots+k_s=k}\ \prod_j\frac{\beta_j^{\alpha_j}\Gamma(k_j+\alpha_j)}{k_j!\,(1+\beta_j)^{k_j+\alpha_j}\Gamma(\alpha_j)}$,\quad $\alpha_j=\dfrac{\mu_j^2}{\sigma_j^2}$, $\beta_j=\dfrac{\mu_j}{\sigma_j^2}$\\
$\LGeneral(a,b)$ & $\dfrac{\beta^\alpha\,\Gamma(k+\alpha)}{k!\,(1+\beta)^{k+\alpha}\,\Gamma(\alpha)}$,\quad $\alpha=\dfrac{\mu^2}{\sigma^2}+a$, $\beta=\dfrac{\mu}{\sigma^2}+b$\\
$\LMean$ & $\LGeneral(0,0)$\\
$\LEff$ & $\LGeneral(1,0)$\\
$\LMS$ & $\LGeneral(\tfrac12,0)\,\sqrt{1+\sigma^2/\mu}$\\
\bottomrule
\end{tabular}
\caption{\textbf{\textit{Likelihood formulas}} for a single bin with $k$ observed events. $\LBB$ and $\LGtwo$ require the sums per MC component; all others only the per-bin totals. In $\LBB$ each MC term is normalized to its saturated value $\LMC(\meffj|\meffj)$, thus canceling the $\Gamma(\meffj+1)$ term such that the $\bm\theta$-dependent effective counts $\meffj$ enter only through the shape, not through its peak height. When the weights within each component are equal, $\meffj$ is the number of MC events of component $j$, and $\LBB$ equals the original likelihood of Barlow and Beeston~\cite{Barlow:1993dm} up to a constant factor. Our recommended likelihood, $\LMS$, is given in the last row.}
\label{tab:formulas}
\end{table}
\FloatBarrier

%======================================================================
\FloatBarrier
\bibliographystyle{JHEP}
\bibliography{references}

\end{document}